\pdfoutput=1  
\documentclass[runningheads]{llncs}

\usepackage{eccv}

\usepackage{eccvabbrv}
\usepackage{graphicx}
\usepackage{booktabs}
\usepackage{multirow}
\usepackage[accsupp]{axessibility}  

\usepackage{hyperref}
\hypersetup{pdftitle={FF-AdaIR: Fidelity-First Training for Real-World All-in-One Image Restoration},pdfauthor={Qirui Chen, Jinyuan Chen, Jun Zhang}}

\graphicspath{{figures/}}

\AtEndPreamble{\creflabelformat{equation}{#2#1#3}}
\newcommand{\final}{\textit{Final}\xspace}

\begin{document}

\title{FF-AdaIR: Fidelity-First Training for Real-World All-in-One Image Restoration}
\titlerunning{FF-AdaIR: Fidelity-First All-in-One Restoration}

\author{Qirui Chen\inst{1,2} \and
Jinyuan Chen\inst{2} \and
Jun Zhang\inst{1}}
\authorrunning{Q.~Chen et al.}

\institute{The Hong Kong University of Science and Technology, Hong Kong SAR, China \and
Zhejiang University, Hangzhou, China}

\maketitle

\begin{abstract}
  Real-world restoration rarely comes with a label.
  A deployed model must undo blur, low light, haze, rain, or snow without being told which of them it is facing.
  This paper describes our solution to the second LoViF all-in-one restoration challenge, which ranks submissions by $\mathit{Final} = \mathrm{PSNR}_Y + 10\cdot\mathrm{SSIM}_Y - 5\cdot\mathrm{LPIPS}$.
  That weighting has an arithmetic consequence we build the whole method around.
  One dB of PSNR buys as much score as 0.2 LPIPS, so generative texture synthesis that sacrifices fidelity is a losing trade here.
  We keep a single blind AdaIR backbone of 28M parameters and concentrate on the recipe.
  We call the resulting solution Fidelity-First AdaIR, or FF-AdaIR.
  The recipe combines a metric-matched objective aligned with the score terms, strictly balanced sampling over the five degradations, a 192$\rightarrow$256$\rightarrow$384 progressive-resolution curriculum, and an $\times$8 dihedral self-ensemble fused by a per-pixel median.
  On a diagnostic split drawn from the training data, the ensemble alone is worth 7.2 \final on deblurring.
  Controlled fine-tunes quantify the recipe, where weight averaging is worth 0.60 \final and a perceptual term still nets out negative despite improving LPIPS.
  Repeating the per-view measurement on an independent real blur benchmark shrinks the gap between views from 11.7 points to 0.37, which locates that asymmetry in the challenge blur data rather than in the trained weights.
  A single weight file, initialized from a public AdaIR checkpoint as the rules permit and trained on the official data alone, reaches a \final score of 31.62 on the official test set with no auxiliary network at test time.
  With this solution we took part in LoViF 2026 The Second Challenge on Real-World All-in-One Image Restoration held in conjunction with ECCV 2026, where FF-AdaIR ranked 15th.
\end{abstract}

\section{Introduction}
\label{sec:intro}

An image taken outside a laboratory is degraded by whatever the scene supplied that day.
The culprit may be defocus or motion blur, underexposure at night, haze, rain streaks, or falling snow, and the degradation type is not known at test time.
Shipping five specialist models, one per degradation, multiplies memory, maintenance, and the risk of picking the wrong specialist.
All-in-one image restoration asks for a single network that absorbs this uncertainty, and it has developed quickly from label-conditioned multi-head designs~\cite{dl,li2020allinone} to blind methods that infer the degradation internally~\cite{adair,airnet,promptir,idr}.

LoViF 2026 The Second Challenge on Real-World All-in-One Image Restoration\footnote{\url{https://www.codabench.org/competitions/16376}} makes the problem concrete with 24,500 real captured training pairs at $512\times512$ resolution, 4,900 for each of the five degradations above, and a blind 500-image test set on which submissions are ranked by a single composite score,
\begin{equation}
  \mathit{Final} \;=\; \mathrm{PSNR}_Y \;+\; 10\cdot\mathrm{SSIM}_Y \;-\; 5\cdot\mathrm{LPIPS}. \label{eq:score}
\end{equation}
The organizers additionally require that all five degradations be handled by one network with one parameter file, ruling out per-task routing at the system level.

Our starting point is the arithmetic of \cref{eq:score} rather than a new architecture.
Under this weighting, a full dB of PSNR, 0.1 of SSIM, and 0.2 of LPIPS are each worth exactly one point.
A perceptual fine-tune of the kind that helps on perception-oriented benchmarks typically buys 0.05 to 0.1 LPIPS and costs 0.5 to 1.5\,dB of PSNR.
That is the trade the perception-distortion literature describes~\cite{blau2018}, and it is roughly what ESRGAN pays relative to its PSNR-oriented counterpart~\cite{esrgan}, so under \cref{eq:score} it nets out negative in almost every realistic case.
In effect the metric chooses the model family before any experiment is run.
The first edition of the challenge is consistent with this reading, since the runner-up built on a large diffusion backbone yet was overtaken by a regression-style model, and the top three scores sat within 1.3 points of each other, 33.86 for the winner against 32.63 for third place~\cite{lovif1}.
We therefore commit to pure regression and spend our effort on the training recipe instead of the generator.

Concretely, we keep the stock AdaIR backbone~\cite{adair}, a blind 28M-parameter network whose frequency-adaptive modulation matches the spectral spread of the five degradations.
We train it with an objective aligned term by term with \cref{eq:score}, using mini-batches that always contain the five degradations in equal parts, with a three-stage curriculum that raises the training patch size from $192$ to $384$ and so closes the gap to $512\times512$ full-image inference, and with an eight-view flip and rotation ensemble collapsed to a per-pixel median at test time.
We call the resulting solution FF-AdaIR, short for Fidelity-First AdaIR.

Measuring the recipe on a diagnostic split produced one result we did not anticipate.
The self-ensemble, usually good for a few tenths of a point, lifts deblurring by 7.2 \final points.
On the official blur split, a single forward pass depends strongly on image orientation.
Its best view reaches 34.59 \final while the untransformed view drops to 22.87, so the ensemble protects against bad orientations rather than acting as a minor refinement.
\Cref{sec:ablation} quantifies this, and \cref{sec:limitations} shows the failure case that remains.

We make three contributions.
\begin{itemize}
  \item A detailed analysis of test-time enhancement on real degradations with per-view and ensemble-size breakdowns.
  The $\times$8 dihedral median ensemble adds 1.8 \final on average but 7.2 on deblurring, and median and mean fusion differ by less than 0.05 points.
  The gain traces to an orientation asymmetry worth 11.7 \final on official blur, which collapses to 0.37 on the independent RealBlur benchmark and is therefore a property of that blur data rather than of the model.
  \item A fidelity-first recipe for composite-score restoration challenges, combining a Charbonnier loss, a Y-channel SSIM loss of weight 0.5, and a Fourier loss of weight 0.1 with balanced blind sampling and a 192$\rightarrow$256$\rightarrow$384 progressive-resolution curriculum, applied to an unmodified 28M-parameter AdaIR backbone.
  Controlled fine-tunes separate the pieces, showing that weight averaging is worth 0.60 \final and that adding a perceptual term improves LPIPS by 0.026 yet still nets out negative on the score.
  \item With a single weight file and no external training data, FF-AdaIR reaches a \final score of 31.62 on the official test set of LoViF 2026 The Second Challenge on Real-World All-in-One Image Restoration~\cite{lovif1}, ranking 15th.
\end{itemize}

\section{Related Work}
\label{sec:related}

\subsubsection{Single-Task Image Restoration.}
Deblurring, low-light enhancement, dehazing, deraining, and desnowing each carry a decade of task-specific work, from hand-crafted priors to CNNs~\cite{lapsrn,mprnet} and, more recently, restoration Transformers~\cite{nafnet,swinir,uformer,restormer} whose channel attention and gated feed-forward designs now dominate the fidelity benchmarks.
These models are strong but single-purpose.
Applying a separate network per possible degradation is expensive to deploy and assumes the degradation is known, which in the wild it is not.

\subsubsection{All-in-One Image Restoration.}
Early multi-degradation models attached one head or one encoder per corruption and required the degradation label at inference~\cite{ipt,dl,li2020allinone}.
AirNet~\cite{airnet} removed the label with a contrastive degradation encoder.
TransWeather~\cite{transweather} handled multiple weather degradations with learnable weather-type queries.
IDR~\cite{idr} decomposed degradations into learnable physics-inspired ingredients, and TAPE~\cite{tape} embedded a task-agnostic restoration prior.
Prompt-based methods such as PromptIR~\cite{promptir}, ProRes~\cite{prores}, InstructIR~\cite{instructir}, MPerceiver~\cite{mperceiver}, and language-driven variants~\cite{langdriven} inject learned or textual prompts into a shared backbone, while AutoDIR~\cite{autodir} couples restoration with a latent diffusion prior.
AdaIR~\cite{adair} replaces explicit prompts with frequency mining.
It separates feature maps into learned high- and low-frequency bands and modulates them conditioned on the input, on the observation that different degradations occupy different parts of the spectrum.
Among these designs, AdaIR is the one we build on, because it is blind, its frequency modulation matches the spectral spread of the five degradations, and it stays compact at 28M parameters.

\subsubsection{Restoration Challenges.}
The NTIRE and AIM series have long used composite leaderboard scores to balance fidelity and perception, and the $\mathrm{PSNR}_Y + 10\cdot\mathrm{SSIM}_Y - 5\cdot\mathrm{LPIPS}$ formula used here was introduced in the NTIRE 2025 raindrop-removal challenge~\cite{ntire2025raindrop}.
In the first edition of this challenge~\cite{lovif1}, 124 participants registered and 9 submitted valid final entries.
The winner combined a WaveMamba encoder-decoder with pseudo-labeling, while the runner-up finished 0.28 points behind it despite building on a large latent-diffusion backbone.
In other words, the heavy generative prior earned no advantage under this metric.

\begin{figure}[tb]
  \centering
  \includegraphics[width=\linewidth]{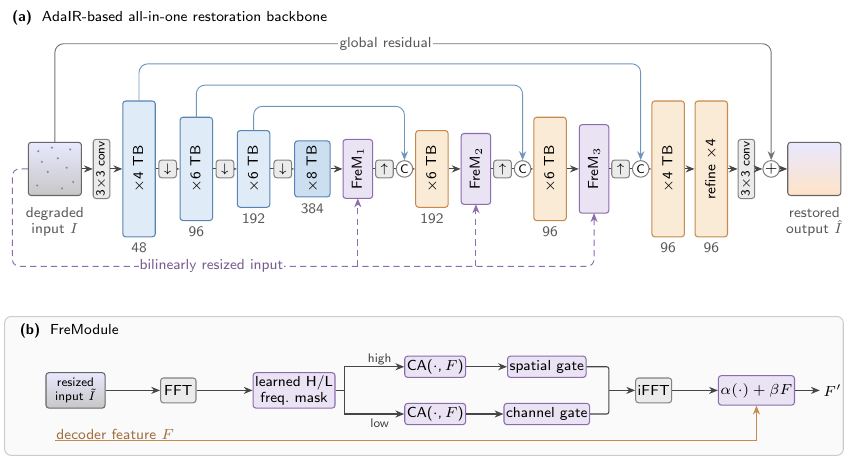}
  \caption{The FF-AdaIR solution.
    The upper panel shows the stock AdaIR backbone~\cite{adair}, a four-level encoder-decoder whose stages carry 4, 6, 6, and 8 Transformer blocks, marked TB, at channel widths 48 to 384.
    The down and up arrows are pixel-unshuffle and pixel-shuffle steps, circles marked C concatenate encoder skip features, followed by a 1$\times$1 convolution, and a global residual connects input to output.
    Three FreModules modulate the decoder features at successive scales, each conditioned on the bilinearly resized input drawn as the dashed line.
    The lower panel gives a simplified view of one FreModule, where the resized input is split into learned high- and low-frequency bands, each band exchanges information with the decoder feature $\mathbf{F}$ through channel-wise cross-attention followed by a spatial or channel gate, and a learnable residual mixes the aggregate back into $\mathbf{F}$.}
  \label{fig:arch}
\end{figure}

\section{Method}
\label{sec:method}

\subsection{Overall Pipeline}
\label{sec:pipeline}

The goal is a single model $\mathcal{M}$ that recovers a clean image $\hat{\mathbf{I}}=\mathcal{M}(\mathbf{I})$ from a degraded input $\mathbf{I}\in\mathbb{R}^{H\times W\times 3}$ without any information about which degradation is present.
The upper panel of \cref{fig:arch} shows the network, a four-level Restormer-style~\cite{restormer} encoder-decoder with channel dimensions 48, 96, 192, and 384 and with 4, 6, 6, and 8 Transformer blocks per level.
Pixel-unshuffle and pixel-shuffle steps resample between levels, four refinement blocks follow the decoder, and a global residual connects input to output.
Each Transformer block pairs multi-Dconv-head transposed attention with a gated-Dconv feed-forward network~\cite{restormer}.
This is the stock AdaIR architecture~\cite{adair} at 28M parameters.
We deliberately left it unmodified, for reasons the score analysis in \cref{sec:objective} makes explicit, and invested the engineering budget in the training procedure of \cref{sec:training} and the test-time protocol of \cref{sec:tta}.

\subsection{Frequency-Adaptive Backbone}
\label{sec:backbone}

What makes AdaIR suited to this particular degradation mix is its frequency modulation path, sketched in the lower panel of \cref{fig:arch}.
At three decoder scales, a FreModule receives the decoder feature $\mathbf{F}$ together with the raw input image bilinearly resized to the feature resolution, and separates the input into high- and low-frequency components with a learned, input-dependent spectral mask.
Each band then exchanges information with $\mathbf{F}$ through channel-wise cross-attention, a spatial gate refines the high band while a channel gate refines the low band, and a learnable residual mixes the result back in.
We refer to the AdaIR paper~\cite{adair} for the module equations, which we use exactly as released.

The five challenge degradations occupy usefully different parts of this decomposition.
Rain streaks and snowflakes are localized high-frequency additive structure, haze veils the image with smooth low-frequency distortion, underexposure suppresses the signal globally, and defocus blur attenuates the high band.
A per-input learned band split therefore lets one set of weights emphasize whichever band the current image needs, which is the property we relied on instead of task labels or routing.

\subsection{Metric-Matched Objective}
\label{sec:objective}

Submissions are ranked by \cref{eq:score}, so we differentiate as much of the score as practical.
The training loss combines two terms that map directly onto the PSNR and SSIM components and a third, spectral term aimed at the artifacts the LPIPS component penalizes.
We write it as
\begin{equation}
  \mathcal{L} \;=\; \underbrace{\mathcal{L}_{\mathrm{char}}}_{\rightarrow\,\mathrm{PSNR}_Y} \;+\; \lambda_s \underbrace{\big(1-\mathrm{SSIM}_Y(\hat{\mathbf{I}},\mathbf{I}^{gt})\big)}_{\rightarrow\,10\,\cdot\,\mathrm{SSIM}_Y} \;+\; \lambda_f \underbrace{\big\lVert\mathcal{F}(\hat{\mathbf{I}})-\mathcal{F}(\mathbf{I}^{gt}) \big\rVert_1}_{\text{artifact suppression}}, \label{eq:loss}
\end{equation}
where $\mathcal{L}_{\mathrm{char}}$ is the Charbonnier penalty~\cite{charbonnier,lapsrn} with $\epsilon=10^{-3}$, $\mathrm{SSIM}_Y$~\cite{zhao2017loss} is computed on the BT.601 luminance channel exactly as the official scorer computes it, and $\mathcal{F}$ is the 2D Fourier transform, following the frequency-reconstruction loss of~\cite{mimounet}.
The spectral term is a proxy, not a differentiable copy of LPIPS.
It penalizes the repetitive spectral deviations that perceptual metrics react to while staying compatible with the fidelity terms.
A direct AlexNet-LPIPS term is present during the first training stage only, with per-stage weights listed in \cref{sec:details}.
We raised $\lambda_s$ and dropped the LPIPS term after Stage~I because SSIM carries a factor of ten in the score while the LPIPS gradient was costing PSNR.
The Stage~I weight of 0.05 is small on purpose, and \cref{sec:ablation} shows that a larger weight in the later stages costs more fidelity than it returns.
The loss is always evaluated in fp32, including under mixed-precision training.

\begin{figure}[tb]
  \centering
  \includegraphics[width=\linewidth]{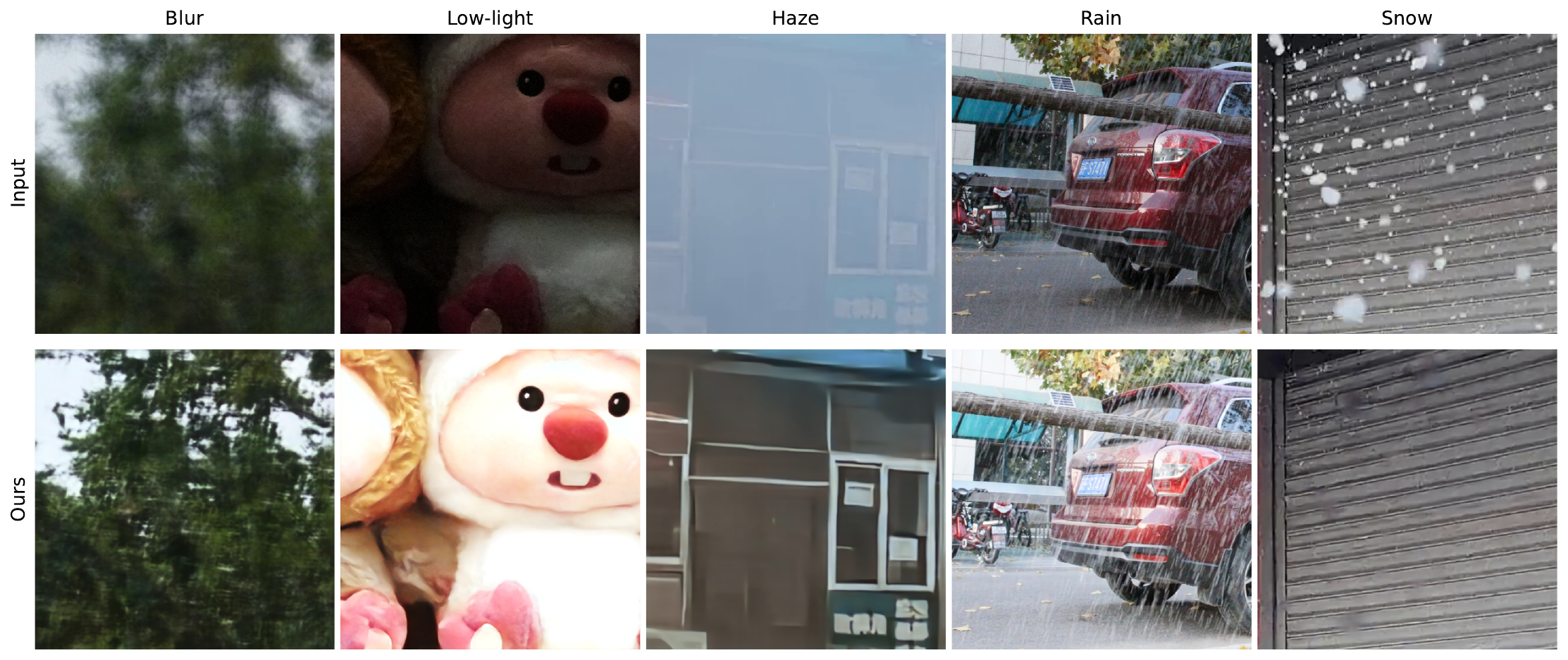}
  \caption{Restorations on the official test set, for which no ground truth is available, one column per degradation.
    Examples are selected automatically at the 90th percentile of input-output change within each degradation rather than hand-picked.}
  \label{fig:test}
\end{figure}

\begin{figure}[tb]
  \centering
  \includegraphics[width=0.86\linewidth]{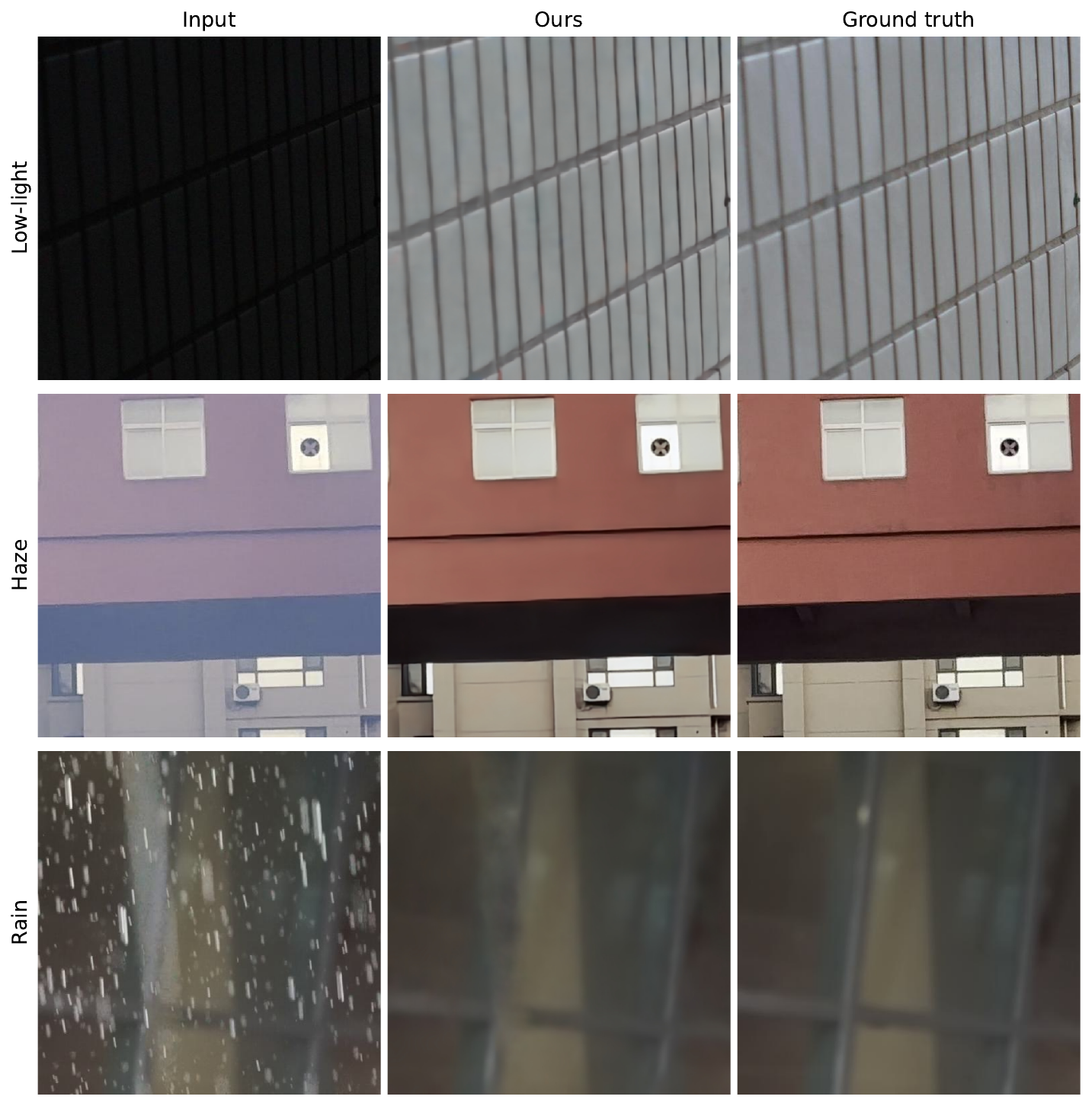}
  \caption{Diagnostic-split pairs with ground truth, one row per degradation, showing the largest per-image \final gain in each.
    Low-light and rain outputs are close to the reference, while the haze output keeps a slight color cast.}
  \label{fig:triptych}
\end{figure}

On the \final scale, 0.01 of SSIM is worth 0.1 points and 0.01 of LPIPS is worth 0.05 points, while a full dB of PSNR is worth 1 point.
A loss that optimizes PSNR alone therefore leaves the cheaper SSIM points on the table, and a strongly perceptual loss buys LPIPS at the price of more PSNR than it returns.
This arithmetic is also why no GAN or diffusion component appears anywhere in the solution.
In a challenge, the metric is part of the problem statement, and we treated it that way.

\subsection{Balanced Blind Training}
\label{sec:training}

\subsubsection{Balanced Sampling.}
The training set is balanced by construction at 4,900 pairs per degradation, but random batching still produces batches dominated by one task, and easy tasks generate most of the gradient signal early in training.
A batch sampler enforces exactly equal counts of the five degradations in every mini-batch, sharded across data-parallel ranks with disjoint strides.
The degradation identity is used only by the sampler.
The network never sees it.

\subsubsection{Progressive-Resolution Curriculum.}
Training runs in three stages of decreasing length, starting from the public five-task AdaIR checkpoint~\cite{adair} on $192^2$ crops, then $256^2$, then a short final stage on $384^2$, with the peak learning rate reduced at each transition.
Exact schedules, batch sizes, and loss weights per stage are given in \cref{sec:details}.
The curriculum exists because the test set is $512\times512$ full images.
A model trained only on $192$ crops sees receptive-field statistics it will never see again at test time, and the final stage narrows that gap at a fraction of the Stage~I cost.
One implementation note is that \texttt{torch.fft} rejects bf16 inputs, so the FreModule FFTs are computed in fp32 and cast back.
This two-line change is the only edit we made to the network code, and it is what makes the bf16 mixed-precision final stage possible.

\subsubsection{Weight Averaging.}
An exponential moving average of the weights with decay 0.999, updated every step~\cite{polyak}, is maintained throughout, and the submitted parameter file is the Stage~III EMA and nothing else.

\subsection{Test-Time Enhancement}
\label{sec:tta}

At test time we apply a single enhancement, an $\times$8 self-ensemble over the dihedral group~\cite{edsr,sevenways}.
Each input is restored under all eight flip and rotation transforms, the outputs are mapped back, and we fuse the ensemble with a \emph{per-pixel median} rather than the conventional mean.
The restored image is
\begin{equation}
  \hat{\mathbf{I}} \;=\; \operatorname*{median}_{k=1,\dots,8} \; T_k^{-1}\!\big(\mathcal{M}(T_k(\mathbf{I}))\big), \label{eq:tta}
\end{equation}
where $T_k$ ranges over the eight compositions of horizontal flip and $90^\circ$ rotations.
The median discards per-view outliers instead of averaging them in, which shows up as a small LPIPS advantage on average over mean fusion, quantified in \cref{sec:ablation}.
On the fidelity metrics the two are within noise of each other.
Inputs are reflect-padded to a multiple of 16 and processed as full images without tiling, and outputs are written as quality-96 JPEG with chroma subsampling disabled, per the challenge protocol.
The ensemble raises inference cost roughly eightfold, with exact timings in \cref{sec:details}, and the score improvement in \cref{tab:tta} justifies it many times over.
No auxiliary network of any kind, whether VAE, CLIP, LPIPS, or diffusion prior, is used at inference.

\begin{table}[tb]
  \caption{Official test-set result of our submission in LoViF 2026 The Second Challenge on Real-World All-in-One Image Restoration, using the organizers' evaluation of 500 test images whose ground truth is withheld.}
  \label{tab:official}
  \centering
  \small
  \begin{tabular}{lccccc}
    \toprule
    Method & Params & PSNR$_Y\uparrow$ & SSIM$_Y\uparrow$ & LPIPS$\downarrow$ & \textit{Final}$\uparrow$ \\
    \midrule
    \textbf{FF-AdaIR} & \textbf{28M} & \textbf{25.0} & \textbf{0.81} & \textbf{0.29} & \textbf{31.62} \\
    \bottomrule
  \end{tabular}
\end{table}

\section{Experiments}
\label{sec:experiments}

\subsection{Dataset and Implementation Details}
\label{sec:details}

\subsubsection{Dataset.}
We follow the official challenge protocol and train exclusively on the released data, 24,500 pairs of degraded and clean images at $512\times512$, evenly split over blur, low-light, haze, rain, and snow and sourced from curated subsets of FoundIR~\cite{foundir} and WeatherBench~\cite{weatherbench}.
No external dataset, generated data, or pseudo-labeling is used.
The only external artifact is the public five-task AdaIR checkpoint~\cite{adair} used as the Stage~I initialization, which the challenge rules permit.
Since ground-truth images for the official test set are withheld by the organizers, all per-degradation analysis in \cref{sec:results,sec:ablation} uses a 250-pair diagnostic split taken from the end of the training set, namely the last 50 pairs of each degradation.
The split overlaps the training data of the submitted model, so we use it for relative comparisons between configurations of our own model and read its absolute numbers accordingly.

\subsubsection{Evaluation Protocol.}
We reimplemented the official metric of \cref{eq:score} and validated it against an independent implementation, with agreement within 0.04\,dB PSNR and $2\times10^{-4}$ SSIM.
PSNR and SSIM are computed on the BT.601 Y channel~\cite{ssim}, LPIPS uses AlexNet weights v0.1~\cite{lpips} on inputs scaled to the range $-1$ to $1$, and no border is cropped.
All numbers are computed on the saved quality-96 JPEG files, not on in-memory tensors.
JPEG measurably lowers PSNR, and skipping it silently inflates scores.

\subsubsection{Implementation Details.}
The model is trained end-to-end in PyTorch 2.4.1 with distributed data parallelism on eight A100-80GB GPUs, seven of them in Stage~III.
The three stages run 180, 40, and 20 epochs on $192^2$, $256^2$, and $384^2$ crops with global batch sizes 80, 80, and 70 and peak learning rates $3\times10^{-4}$, $5\times10^{-5}$, and $2\times10^{-5}$, each under warmup plus cosine decay, using AdamW~\cite{adamw} with $\beta_1=0.9$ and $\beta_2=0.999$.
The loss of \cref{eq:loss} uses $\lambda_s=0.5$ and $\lambda_f=0.1$.
Stage~I instead used $\lambda_s=0.3$ together with an LPIPS term of weight 0.05.
Gradients are clipped to 0.5, and augmentation is random cropping, flips, and $90^\circ$ rotations.
The submitted weight file is the Stage~III EMA with decay 0.999, holding 28M parameters in a single \texttt{state\_dict}.
Inference on one A100 takes 3.0\,s per $512\times512$ image with the $\times$8 ensemble and 0.4\,s without.

\begin{table}[tb]
  \caption{Per-degradation results of the submitted configuration on our 250-pair diagnostic split, against the unprocessed degraded inputs.
    The split was seen during training, as \cref{sec:details} explains.
    Read rows relatively, not as absolute test performance.}
  \label{tab:perdeg}
  \centering
  \small
  \setlength{\tabcolsep}{4.5pt}
  \begin{tabular}{llcccccc}
    \toprule
    & Metric & Blur & Low-light & Haze & Rain & Snow & Avg \\
    \midrule
    \multirow{4}{*}{Input}
    & PSNR$_Y\uparrow$ & 19.91 & 11.20 & 17.01 & 27.66 & 24.77 & 20.11 \\
    & SSIM$_Y\uparrow$ & 0.598 & 0.553 & 0.687 & 0.845 & 0.847 & 0.706 \\
    & LPIPS$\downarrow$ & 0.489 & 0.575 & 0.415 & 0.375 & 0.173 & 0.406 \\
    & \textit{Final}$\uparrow$ & 23.44 & 13.86 & 21.80 & 34.24 & 32.38 & 25.14 \\
    \midrule
    \multirow{4}{*}{Ours}
    & PSNR$_Y\uparrow$ & 23.73 & 33.44 & 27.31 & 37.97 & 31.27 & 30.74 \\
    & SSIM$_Y\uparrow$ & 0.762 & 0.949 & 0.819 & 0.965 & 0.910 & 0.881 \\
    & LPIPS$\downarrow$ & 0.249 & 0.169 & 0.262 & 0.143 & 0.117 & 0.188 \\
    & \textit{Final}$\uparrow$ & 30.10 & 42.09 & 34.19 & 46.91 & 39.78 & 38.61 \\
    \bottomrule
  \end{tabular}
\end{table}

\subsection{Results and Analysis}
\label{sec:results}

\Cref{tab:official} reports the official evaluation of our submission, a \final score of 31.62 with components 25.0\,dB PSNR$_Y$, 0.81 SSIM$_Y$, and 0.29 LPIPS, each component independently rounded.
A per-degradation breakdown of the test score is not released to participants, which is what the diagnostic split below is for.
Read against the first edition~\cite{lovif1}, where nine teams produced valid submissions from 124 registrations and the winning entry reached 33.86, our score sits just under the published top five while using roughly a quarter of the parameters of the third-placed entry at 104.42M.

\Cref{tab:perdeg} breaks the same model down by degradation, and the gains are far from uniform.
Low-light enhancement gains 28.2 \final points over the unprocessed inputs and deraining gains 12.7.
Desnowing gains 7.4, a smaller margin because flakes cover little of the frame, so snow inputs already score 32.38.
Deblurring gains 6.7, the weakest restoration of the five, even though its LPIPS improves from 0.489 to 0.249, a larger LPIPS improvement than on every task except low-light.
Deblurring is the bottleneck of our solution, and \cref{sec:limitations} returns to it.

\begin{table}[tb]
  \caption{Objective and weight averaging, measured by a controlled fine-tune of the submitted weights on the diagnostic split with a single forward pass.
    Every run sees the same data, schedule, batch size and patch size, and differs only in the row label.
    Metrics are averaged over the five degradations, with the deblurring \final added because the objective moves it most.
    The submitted model scores 36.77 in this setting, so the control row reproduces the operating point.}
  \label{tab:objective}
  \centering
  \small
  \begin{tabular}{lccccc}
    \toprule
    Configuration & PSNR$_Y\uparrow$ & SSIM$_Y\uparrow$ & LPIPS$\downarrow$ & \textit{Final}$\uparrow$ & Blur \textit{Final}$\uparrow$ \\
    \midrule
    Charbonnier only & 29.40 & 0.827 & 0.201 & 36.67 & 22.60 \\
    $+$ Fourier & 29.53 & 0.825 & 0.199 & 36.78 & 23.05 \\
    $+$ Fourier $+$ SSIM$_Y$ & 29.51 & 0.826 & 0.198 & 36.78 & 22.92 \\
    $+$ LPIPS, weight 0.5 & 29.43 & 0.817 & 0.172 & 36.74 & 21.90 \\
    \midrule
    control, no EMA & 28.97 & 0.821 & 0.199 & 36.18 & 23.09 \\
    \bottomrule
  \end{tabular}
\end{table}

Qualitatively, \cref{fig:test} shows test-set restorations across all five degradations.
The inputs range from near-black low-light shots to heavily veiled haze, and the single network handles all of them with the same weights.
\Cref{fig:triptych} adds ground truth on diagnostic-split pairs.
The restored low-light and rain rows are close to their references, while the haze row retains a slight residual color cast in the sky region.

\subsection{Ablation Study}
\label{sec:ablation}

To isolate each component without mixing in learning-rate or resolution changes, we test individual design choices as controlled changes.
All runs start from the submitted weights and are fine-tuned on the official training data for the same budget of 2,400 optimizer steps, of which a two-epoch warmup leaves 1,200 at the peak learning rate of $5\times10^{-5}$, at patch size 384 with batch size 5 in bf16.
Only the row label of \cref{tab:objective} changes between runs, and every row is scored with a single forward pass so that the test-time ensemble cannot mask the effect.
The control row lands at 36.78 against the submitted model's 36.77, which confirms that the fine-tune leaves the operating point intact and that the differences below are attributable to the change under test rather than to the extra steps.

Weight averaging is the largest single effect we can attribute, since removing EMA and scoring the raw weights costs 0.60 \final.
The cost falls mainly on low-light at 1.7 points and desnowing at 0.9, while blur is marginally better without it at 23.09 against 22.92.
The Fourier term is worth 0.11, mostly through PSNR and mostly on blur.
The Y-channel SSIM term leaves the average score unchanged at this budget, at 36.78 either way, but it does shift the balance in the intended direction, raising SSIM$_Y$ from 0.825 to 0.826 while lowering LPIPS from 0.199 to 0.198, and it is the term the score weights ten times, so we keep it.

\begin{table}[tb]
  \caption{Test-time enhancement ablation on the diagnostic split, with averages over the five degradations plus the deblurring \final where the effect concentrates.
    The submitted configuration is the last row.}
  \label{tab:tta}
  \centering
  \small
  \begin{tabular}{ccccccc}
    \toprule
    $\times$8 ensemble & Fusion & PSNR$_Y\uparrow$ & SSIM$_Y\uparrow$ & LPIPS$\downarrow$ & \textit{Final}$\uparrow$ & Blur \textit{Final}$\uparrow$ \\
    \midrule
     & & 29.50 & 0.826 & 0.198 & 36.77 & 22.87 \\
    \checkmark & mean & 30.78 & 0.882 & 0.190 & 38.65 & 30.23 \\
    \checkmark & median & 30.74 & 0.881 & 0.188 & 38.61 & 30.10 \\
    \bottomrule
  \end{tabular}
\end{table}

\begin{table}[tb]
  \caption{Ensemble size and the orientation asymmetry behind it, in \final scores on the diagnostic split.
    Flip means horizontal flip, and every view is one optional flip followed by one rotation, so flip with rot$180^\circ$ is a vertical flip.
    The eight views are near-interchangeable on four tasks, with std at most 0.23, but differ by up to 11.7 \final on blur.}
  \label{tab:views}
  \centering
  \small
  \setlength{\tabcolsep}{3pt}
  \begin{tabular}{lcccccc}
    \toprule
    Configuration & Blur & Low-light & Haze & Rain & Snow & Avg \\
    \midrule
    \textit{How many views are fused} & & & & & & \\
    1 view, no transform & 22.87 & 41.94 & 33.53 & 46.53 & 38.96 & 36.77 \\
    2 views, mean & 28.77 & 41.98 & 33.84 & 46.68 & 39.42 & 38.14 \\
    4 views, median & 28.53 & 42.02 & 34.14 & 46.90 & 39.74 & 38.26 \\
    8 views, median, submitted & 30.10 & 42.09 & 34.19 & 46.91 & 39.78 & 38.61 \\
    \midrule
    \textit{Each view on its own} & & & & & & \\
    no transform & 22.87 & 41.94 & 33.53 & 46.53 & 38.96 & 36.77 \\
    flip & 34.59 & 41.80 & 33.89 & 46.63 & 39.54 & 39.29 \\
    rot$90^\circ$ & 27.58 & 41.74 & 34.07 & 46.81 & 39.69 & 37.98 \\
    flip, rot$90^\circ$ & 27.78 & 41.90 & 34.06 & 46.70 & 39.60 & 38.01 \\
    rot$180^\circ$ & 34.31 & 41.91 & 34.16 & 46.66 & 39.81 & 39.37 \\
    flip, rot$180^\circ$ & 33.13 & 41.99 & 34.04 & 46.63 & 39.60 & 39.08 \\
    rot$270^\circ$ & 28.32 & 42.02 & 34.08 & 46.79 & 39.60 & 38.16 \\
    flip, rot$270^\circ$ & 28.11 & 41.89 & 33.95 & 46.73 & 39.62 & 38.06 \\
    std over the 8 views & 3.81 & 0.09 & 0.18 & 0.09 & 0.23 & 0.82 \\
    \bottomrule
  \end{tabular}
\end{table}

The perceptual row is the one that tests the premise of \cref{sec:intro} directly.
We test a larger weight of 0.5 here so that the perception-distortion trade-off is clearly observable within the 2,400-step fine-tuning budget.
Adding LPIPS at this weight does what the perceptual literature predicts.
LPIPS improves substantially, from 0.198 to 0.172, which is worth 0.13 points on its own.
It is paid for with 0.009 of SSIM$_Y$ and 0.08\,dB of PSNR, and the balance is a net loss of 0.04 \final.
Deblurring absorbs the worst of it at 1.0 points.
What it does show is that the trade is at best neutral under \cref{eq:score} even when the perceptual gain is real, which is what motivated leaving the term out of the submitted objective.
These are short-budget perturbations around one operating point, so they establish the direction and the local size of each effect rather than what each component contributes when the full schedule is trained from scratch.

\Cref{tab:tta} isolates the test-time ensemble, and \cref{tab:views} takes it apart by view.
Three observations.

First, the ensemble is worth 1.84 \final averaged over the five tasks.
Of the summed per-task gains, 7.2 lands on deblurring alone, lifting it from 22.87 to 30.10 with 4.5\,dB of PSNR and 0.25 SSIM, while the other four tasks gain between 0.15 on low-light and 0.82 on desnowing.
With a standard single forward pass, our deblurred outputs actually score \emph{below} the blurry inputs on \final, 22.87 against 23.44.
The single pass trades so much PSNR and SSIM for its LPIPS improvement that the score arithmetic turns against it.

\begin{figure}[tb]
  \centering
  \includegraphics[width=0.86\linewidth]{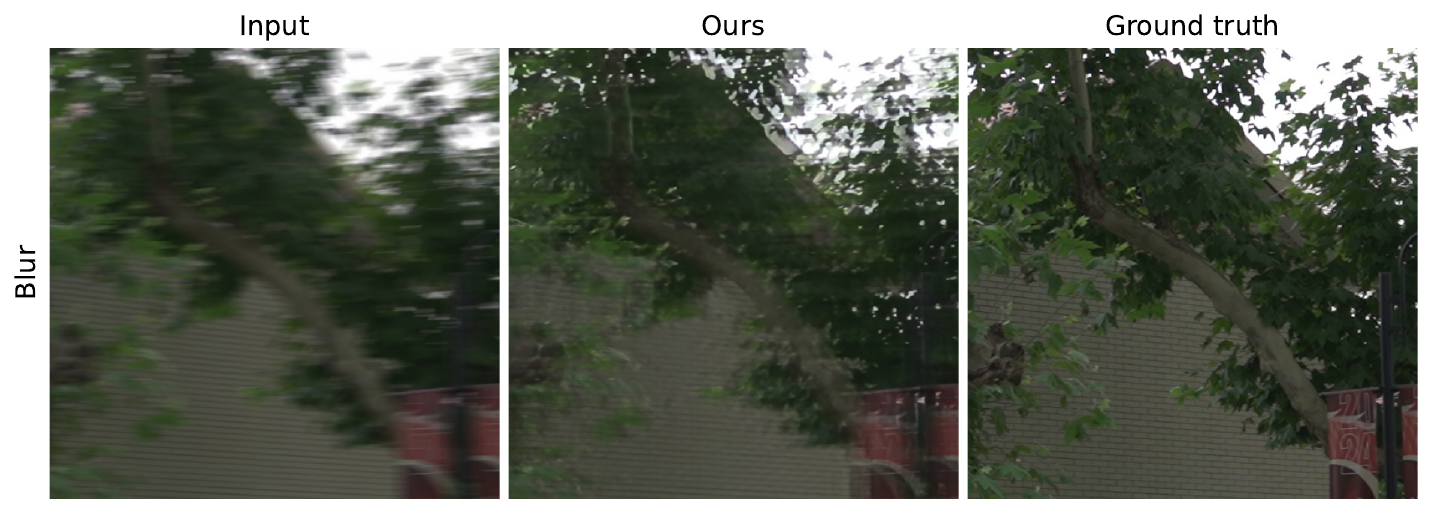}
  \caption{The failure mode that remains, shown on a deblurring case from the diagnostic split selected by the median rather than the worst per-image gain.
    The output removes the motion trail but stays visibly softer than the ground truth in the foliage.}
  \label{fig:blur_limit}
\end{figure}

Second, the per-view breakdown in \cref{tab:views} shows this is not the symmetric averaging effect we assumed when we enabled the ensemble as a routine trick~\cite{edsr,sevenways}.
On blur the eight views split into three tiers.
The untransformed view is the worst at 22.87, the $90^\circ$ and $270^\circ$ rotations sit in the middle at 27.6 to 28.3, and the flip and $180^\circ$ views reach 33.1 to 34.6.
The spread on this one task is 11.7 points, against spreads below 0.9 on the other four.
Notably, the untransformed and rot$180^\circ$ views present the blur trail along the same image axis yet differ by 11.4 points, so kernel direction alone cannot explain the bias.
This was the most surprising measurement of the challenge.
The trained model carries a strong orientation-dependent response on real blur, one that training-time flip and rotation augmentation did not remove.
Candidate causes are the capture setup of the blur subset, which contributes 50 pairs here, and a directional prior inherited from the public AdaIR checkpoint that initialized training.
\Cref{tab:realblur} settles the question in favour of the data.
On this split, always using the rot$180^\circ$ view alone would in fact have outscored the full ensemble, averaging 39.37 against 38.61.
That choice, however, is only known after the fact.
The orientation of the blur in the withheld test set is unknown, so fixing any single view is a bet on that orientation.
\Cref{tab:views} shows what a wrong bet costs on blur, where the untransformed view scores 22.87 and the flip view 34.59, a gap of 11.7 points.
The ensemble needs no such bet, and it is the label-free hedge.
Seen this way, dihedral TTA on real degradations is insurance against the model's own orientation bias rather than a generic averaging refinement, and it earns its cost exactly where the bias is worst.
It recovers 62\% of the gap between the untransformed view and the best single view on blur while preserving the small gains everywhere else.
The four-view row scores below the two-view row on blur because it includes the two weaker $90^\circ$ rotations.

\begin{table}[tb]
  \caption{Does the orientation asymmetry survive off the official data?
    The same submitted weight is run over the eight dihedral views of a 200-image stratified subset of the RealBlur test split~\cite{realblur}, which the model never saw.
    The eight views fall within 0.37 \final of each other here, against 11.7 on the official blur subset in \cref{tab:views}.}
  \label{tab:realblur}
  \centering
  \small
  \begin{tabular}{lcccc}
    \toprule
    Configuration & PSNR$_Y\uparrow$ & SSIM$_Y\uparrow$ & LPIPS$\downarrow$ & \textit{Final}$\uparrow$ \\
    \midrule
    degraded input & 27.89 & 0.846 & 0.214 & 35.29 \\
    \midrule
    \textit{Each view on its own} & & & & \\
    no transform & 25.09 & 0.811 & 0.230 & 32.05 \\
    flip & 25.11 & 0.813 & 0.230 & 32.09 \\
    rot$90^\circ$ & 25.03 & 0.810 & 0.233 & 31.96 \\
    flip, rot$90^\circ$ & 25.01 & 0.810 & 0.231 & 31.96 \\
    rot$180^\circ$ & 25.05 & 0.811 & 0.230 & 32.01 \\
    flip, rot$180^\circ$ & 24.98 & 0.807 & 0.229 & 31.91 \\
    rot$270^\circ$ & 24.88 & 0.804 & 0.230 & 31.77 \\
    flip, rot$270^\circ$ & 24.81 & 0.807 & 0.232 & 31.72 \\
    std over the 8 views & 0.10 & 0.003 & 0.001 & 0.12 \\
    \midrule
    \textit{How many views are fused} & & & & \\
    2 views, mean & 25.40 & 0.819 & 0.239 & 32.39 \\
    4 views, median & 25.80 & 0.824 & 0.239 & 32.84 \\
    8 views, median, submitted & 25.67 & 0.824 & 0.242 & 32.70 \\
    \bottomrule
  \end{tabular}
\end{table}

Third, median and mean fusion are nearly a wash.
Mean edges the median by 0.04 \final through slightly higher PSNR, the median is better on LPIPS on average at 0.188 against 0.190, and we selected the median before these measurements existed, for robustness to per-view outliers.
By the numbers, either choice would have been fine.

\subsubsection{Does the Asymmetry Follow the Model or the Data?}
The two candidate causes above are the capture setup of the official blur subset and a directional prior in the public checkpoint that initialized training, and they make opposite predictions on data the model has never seen.
We therefore repeat the per-view measurement on the RealBlur test split~\cite{realblur}, an independent benchmark of real camera blur with aligned sharp references, using a 200-image subset drawn evenly across 40 of its 50 test scenes and the same metric and JPEG protocol as everywhere else.
\Cref{tab:realblur} gives the answer.
The eight views land within 0.37 \final of each other with a standard deviation of 0.12, against a spread of 11.7 and a standard deviation of 3.81 on the official blur subset.
The asymmetry does not travel with the weights, so we attribute it to the official blur subset rather than to the architecture or to the initialization, and we would not expect a model trained this way to carry an orientation bias into deployment.

Two further observations transfer.
Every single view again scores below the degraded input, 32.0 against 35.29, which is the same failure mode that \cref{tab:views} shows on official blur and confirms it is not an artifact of a split the model had seen.
Part of the gap is a tone error rather than a sharpness error, since 28.5\% of the restored images come out more than 10\% brighter than their reference, consistent with a blind model reading dim real captures as low-light inputs and enhancing them.
The ensemble also keeps its value under this domain shift, with the four-view fusion at 32.84 and the submitted eight-view median at 32.70, both above every individual view.
With the views nearly interchangeable here, the ordering of the two fusion sizes reverses relative to official blur, which is consistent with the ensemble earning its cost from the asymmetry rather than from averaging alone.

\subsection{Limitations}
\label{sec:limitations}

We keep the 28M AdaIR backbone fixed to test the training and test recipe alone, and leave testing on other backbones to future work.
On deblurring, fine leaf details remain softer than the ground truth in \cref{fig:blur_limit}, so adding a lightweight deblurring module is a natural next step.

\section{Conclusion}
\label{sec:conclusion}

On the official test set, the single weight file we submitted reaches a \final score of 31.62, placing 15th in LoViF 2026 The Second Challenge on Real-World All-in-One Image Restoration.
The transferable lesson of FF-AdaIR lies less in the training recipe than in what measuring the recipe revealed.
The recipe itself is a score-aligned loss with balanced blind sampling and a resolution curriculum on an unmodified AdaIR backbone.
On real blur the routine $\times$8 self-ensemble acts not as a refinement but as a rescue, worth 7.2 points on our diagnostic split, and the eight views it fuses are far from equivalent there.
Repeating that measurement on the independent RealBlur benchmark shrinks the gap between views from 11.7 points to 0.37, which places the asymmetry in the challenge blur data rather than in the trained weights.
Deblurring is also where the recipe stops working, because regression answers kernel uncertainty with softness, and adding an explicit deblurring module to a fidelity-first pipeline is a natural next step.

\bibliographystyle{splncs04}
\bibliography{main}

@inproceedings{mperceiver,
  author    = {Ai, Yuang and Huang, Huaibo and Zhou, Xiaoqiang and Wang, Jiexiang and He, Ran},
  title     = {Multimodal Prompt Perceiver: Empower Adaptiveness, Generalizability and Fidelity for All-in-One Image Restoration},
  booktitle = {IEEE/CVF Conference on Computer Vision and Pattern Recognition (CVPR)},
  year      = {2024}
}

@inproceedings{blau2018,
  author    = {Blau, Yochai and Michaeli, Tomer},
  title     = {The Perception-Distortion Tradeoff},
  booktitle = {IEEE/CVF Conference on Computer Vision and Pattern Recognition (CVPR)},
  year      = {2018}
}

@inproceedings{charbonnier,
  author    = {Charbonnier, Pierre and Blanc-F{\'e}raud, Laure and Aubert, Gilles and Barlaud, Michel},
  title     = {Two Deterministic Half-Quadratic Regularization Algorithms for Computed Imaging},
  booktitle = {IEEE International Conference on Image Processing (ICIP)},
  year      = {1994}
}

@inproceedings{ipt,
  author    = {Chen, Hanting and Wang, Yunhe and Guo, Tianyu and Xu, Chang and Deng, Yiping and Liu, Zhenhua and Ma, Siwei and Xu, Chunjing and Xu, Chao and Gao, Wen},
  title     = {Pre-Trained Image Processing Transformer},
  booktitle = {IEEE/CVF Conference on Computer Vision and Pattern Recognition (CVPR)},
  year      = {2021}
}

@inproceedings{nafnet,
  author    = {Chen, Liangyu and Chu, Xiaojie and Zhang, Xiangyu and Sun, Jian},
  title     = {Simple Baselines for Image Restoration},
  booktitle = {European Conference on Computer Vision (ECCV)},
  year      = {2022}
}

@inproceedings{lovif1,
  author    = {Chen, Xiang and Li, Hao and Dong, Jiangxin and Pan, Jinshan and Li, Xin and He, Xin and others},
  title     = {{LoViF} 2026 Challenge on Real-World All-in-One Image Restoration: Methods and Results},
  booktitle = {IEEE/CVF Conference on Computer Vision and Pattern Recognition Workshops (CVPRW)},
  year      = {2026}
}

@inproceedings{mimounet,
  author    = {Cho, Sung-Jin and Ji, Seo-Won and Hong, Jun-Pyo and Jung, Seung-Won and Ko, Sung-Jea},
  title     = {Rethinking Coarse-to-Fine Approach in Single Image Deblurring},
  booktitle = {IEEE/CVF International Conference on Computer Vision (ICCV)},
  year      = {2021}
}

@inproceedings{instructir,
  author    = {Conde, Marcos V. and Geigle, Gregor and Timofte, Radu},
  title     = {{InstructIR}: High-Quality Image Restoration Following Human Instructions},
  booktitle = {European Conference on Computer Vision (ECCV)},
  year      = {2024}
}

@inproceedings{adair,
  author    = {Cui, Yuning and Zamir, Syed Waqas and Khan, Salman and Knoll, Alois and Shah, Mubarak and Khan, Fahad Shahbaz},
  title     = {{AdaIR}: Adaptive All-in-One Image Restoration via Frequency Mining and Modulation},
  booktitle = {International Conference on Learning Representations (ICLR)},
  year      = {2025}
}

@article{dl,
  author    = {Fan, Qingnan and Chen, Dongdong and Yuan, Lu and Hua, Gang and Yu, Nenghai and Chen, Baoquan},
  title     = {A General Decoupled Learning Framework for Parameterized Image Operators},
  journal   = {IEEE Transactions on Pattern Analysis and Machine Intelligence},
  volume    = {43},
  number    = {1},
  pages     = {33--47},
  year      = {2021}
}

@inproceedings{weatherbench,
  author    = {Guan, Qiyuan and Yang, Qianfeng and Chen, Xiang and Song, Tianyu and Jin, Guiyue and Jin, Jiyu},
  title     = {{WeatherBench}: A Real-World Benchmark Dataset for All-in-One Adverse Weather Image Restoration},
  booktitle = {ACM International Conference on Multimedia (ACM MM)},
  year      = {2025}
}

@inproceedings{autodir,
  author    = {Jiang, Yitong and Zhang, Zhaoyang and Xue, Tianfan and Gu, Jinwei},
  title     = {{AutoDIR}: Automatic All-in-One Image Restoration with Latent Diffusion},
  booktitle = {European Conference on Computer Vision (ECCV)},
  year      = {2024}
}

@inproceedings{lapsrn,
  author    = {Lai, Wei-Sheng and Huang, Jia-Bin and Ahuja, Narendra and Yang, Ming-Hsuan},
  title     = {Deep {Laplacian} Pyramid Networks for Fast and Accurate Super-Resolution},
  booktitle = {IEEE/CVF Conference on Computer Vision and Pattern Recognition (CVPR)},
  year      = {2017}
}

@inproceedings{airnet,
  author    = {Li, Boyun and Liu, Xiao and Hu, Peng and Wu, Zhongqin and Lv, Jiancheng and Peng, Xi},
  title     = {All-in-One Image Restoration for Unknown Corruption},
  booktitle = {IEEE/CVF Conference on Computer Vision and Pattern Recognition (CVPR)},
  year      = {2022}
}

@inproceedings{foundir,
  author    = {Li, Hao and Chen, Xiang and Dong, Jiangxin and Tang, Jinhui and Pan, Jinshan},
  title     = {{FoundIR}: Unleashing Million-Scale Training Data to Advance Foundation Models for Image Restoration},
  booktitle = {IEEE/CVF International Conference on Computer Vision (ICCV)},
  year      = {2025}
}

@inproceedings{li2020allinone,
  author    = {Li, Ruoteng and Tan, Robby T. and Cheong, Loong-Fah},
  title     = {All in One Bad Weather Removal Using Architectural Search},
  booktitle = {IEEE/CVF Conference on Computer Vision and Pattern Recognition (CVPR)},
  year      = {2020}
}

@inproceedings{ntire2025raindrop,
  author    = {Li, Xin and Jin, Yeying and Jin, Xin and Wu, Zongwei and Li, Bingchen and Wang, Yufei and others},
  title     = {{NTIRE} 2025 Challenge on Day and Night Raindrop Removal for Dual-Focused Images: Methods and Results},
  booktitle = {IEEE/CVF Conference on Computer Vision and Pattern Recognition Workshops (CVPRW)},
  year      = {2025}
}

@inproceedings{swinir,
  author    = {Liang, Jingyun and Cao, Jiezhang and Sun, Guolei and Zhang, Kai and Van Gool, Luc and Timofte, Radu},
  title     = {{SwinIR}: Image Restoration Using {Swin} {Transformer}},
  booktitle = {IEEE/CVF International Conference on Computer Vision Workshops (ICCVW)},
  year      = {2021}
}

@inproceedings{edsr,
  author    = {Lim, Bee and Son, Sanghyun and Kim, Heewon and Nah, Seungjun and Lee, Kyoung Mu},
  title     = {Enhanced Deep Residual Networks for Single Image Super-Resolution},
  booktitle = {IEEE/CVF Conference on Computer Vision and Pattern Recognition Workshops (CVPRW)},
  year      = {2017}
}

@inproceedings{tape,
  author    = {Liu, Lin and Xie, Lingxi and Zhang, Xiaopeng and Yuan, Shanxin and Chen, Xiangyu and Zhou, Wengang and Li, Houqiang and Tian, Qi},
  title     = {{TAPE}: Task-Agnostic Prior Embedding for Image Restoration},
  booktitle = {European Conference on Computer Vision (ECCV)},
  year      = {2022}
}

@inproceedings{adamw,
  author    = {Loshchilov, Ilya and Hutter, Frank},
  title     = {Decoupled Weight Decay Regularization},
  booktitle = {International Conference on Learning Representations (ICLR)},
  year      = {2019}
}

@article{prores,
  author    = {Ma, Jiaqi and Cheng, Tianheng and Wang, Guoli and Zhang, Qian and Wang, Xinggang and Zhang, Lefei},
  title     = {{ProRes}: Exploring Degradation-Aware Visual Prompt for Universal Image Restoration},
  journal   = {arXiv preprint arXiv:2306.13653},
  year      = {2023}
}

@article{polyak,
  author    = {Polyak, B. T. and Juditsky, A. B.},
  title     = {Acceleration of Stochastic Approximation by Averaging},
  journal   = {SIAM Journal on Control and Optimization},
  volume    = {30},
  number    = {4},
  pages     = {838--855},
  year      = {1992}
}

@inproceedings{promptir,
  author    = {Potlapalli, Vaishnav and Zamir, Syed Waqas and Khan, Salman and Khan, Fahad Shahbaz},
  title     = {{PromptIR}: Prompting for All-in-One Image Restoration},
  booktitle = {Advances in Neural Information Processing Systems (NeurIPS)},
  year      = {2023}
}

@inproceedings{realblur,
  author    = {Rim, Jaesung and Lee, Haeyun and Won, Jucheol and Cho, Sunghyun},
  title     = {Real-World Blur Dataset for Learning and Benchmarking Deblurring Algorithms},
  booktitle = {European Conference on Computer Vision (ECCV)},
  year      = {2020}
}

@inproceedings{sevenways,
  author    = {Timofte, Radu and Rothe, Rasmus and Van Gool, Luc},
  title     = {Seven Ways to Improve Example-Based Single Image Super Resolution},
  booktitle = {IEEE/CVF Conference on Computer Vision and Pattern Recognition (CVPR)},
  year      = {2016}
}

@inproceedings{transweather,
  author    = {Valanarasu, Jeya Maria Jose and Yasarla, Rajeev and Patel, Vishal M.},
  title     = {{TransWeather}: Transformer-Based Restoration of Images Degraded by Adverse Weather Conditions},
  booktitle = {IEEE/CVF Conference on Computer Vision and Pattern Recognition (CVPR)},
  year      = {2022}
}

@inproceedings{esrgan,
  author    = {Wang, Xintao and Yu, Ke and Wu, Shixiang and Gu, Jinjin and Liu, Yihao and Dong, Chao and Qiao, Yu and Loy, Chen Change},
  title     = {{ESRGAN}: Enhanced Super-Resolution Generative Adversarial Networks},
  booktitle = {European Conference on Computer Vision Workshops (ECCVW)},
  year      = {2018}
}

@inproceedings{uformer,
  author    = {Wang, Zhendong and Cun, Xiaodong and Bao, Jianmin and Zhou, Wengang and Liu, Jianzhuang and Li, Houqiang},
  title     = {{Uformer}: A General {U}-Shaped Transformer for Image Restoration},
  booktitle = {IEEE/CVF Conference on Computer Vision and Pattern Recognition (CVPR)},
  year      = {2022}
}

@article{ssim,
  author    = {Wang, Zhou and Bovik, Alan C. and Sheikh, Hamid R. and Simoncelli, Eero P.},
  title     = {Image Quality Assessment: From Error Visibility to Structural Similarity},
  journal   = {IEEE Transactions on Image Processing},
  volume    = {13},
  number    = {4},
  pages     = {600--612},
  year      = {2004}
}

@inproceedings{langdriven,
  author    = {Yang, Hao and Pan, Liyuan and Yang, Yan and Liang, Wei},
  title     = {Language-Driven All-in-One Adverse Weather Removal},
  booktitle = {IEEE/CVF Conference on Computer Vision and Pattern Recognition (CVPR)},
  year      = {2024}
}

@inproceedings{restormer,
  author    = {Zamir, Syed Waqas and Arora, Aditya and Khan, Salman and Hayat, Munawar and Khan, Fahad Shahbaz and Yang, Ming-Hsuan},
  title     = {{Restormer}: Efficient Transformer for High-Resolution Image Restoration},
  booktitle = {IEEE/CVF Conference on Computer Vision and Pattern Recognition (CVPR)},
  year      = {2022}
}

@inproceedings{mprnet,
  author    = {Zamir, Syed Waqas and Arora, Aditya and Khan, Salman and Hayat, Munawar and Khan, Fahad Shahbaz and Yang, Ming-Hsuan and Shao, Ling},
  title     = {Multi-Stage Progressive Image Restoration},
  booktitle = {IEEE/CVF Conference on Computer Vision and Pattern Recognition (CVPR)},
  year      = {2021}
}

@inproceedings{idr,
  author    = {Zhang, Jinghao and Huang, Jie and Yao, Mingde and Yang, Zizheng and Yu, Hu and Zhou, Man and Zhao, Feng},
  title     = {Ingredient-Oriented Multi-Degradation Learning for Image Restoration},
  booktitle = {IEEE/CVF Conference on Computer Vision and Pattern Recognition (CVPR)},
  year      = {2023}
}

@inproceedings{lpips,
  author    = {Zhang, Richard and Isola, Phillip and Efros, Alexei A. and Shechtman, Eli and Wang, Oliver},
  title     = {The Unreasonable Effectiveness of Deep Features as a Perceptual Metric},
  booktitle = {IEEE/CVF Conference on Computer Vision and Pattern Recognition (CVPR)},
  year      = {2018}
}

@article{zhao2017loss,
  author    = {Zhao, Hang and Gallo, Orazio and Frosio, Iuri and Kautz, Jan},
  title     = {Loss Functions for Image Restoration With Neural Networks},
  journal   = {IEEE Transactions on Computational Imaging},
  volume    = {3},
  number    = {1},
  pages     = {47--57},
  year      = {2017}
}

\end{document}